\documentclass[10pt,aps,prd,notitlepage,twocolumn,superscriptaddress,nofootinbib,amsmath,amssymb]{revtex4-2}

\usepackage[utf8]{inputenc}
\usepackage{dsfont}
\usepackage{dcolumn}
\usepackage{amssymb}
\usepackage{graphicx}
\usepackage{amsmath}
\usepackage{bm}
\usepackage{xcolor}
\usepackage{mathtools}
\usepackage{tabularx}
\usepackage{lipsum}
\usepackage{amsmath}
\usepackage{centernot}
\usepackage{enumitem}
\usepackage{hyperref}
\usepackage{booktabs}
\usepackage{tikz}
\usepackage{empheq,etoolbox}
\patchcmd{\subequations}% <cmd>
  {\theparentequation\alph{equation}}% <search>
  {\theparentequation.\alph{equation}}% <replace>
  {}{}% <success><failure

\def\checkmark{\tikz\fill[scale=0.4](0,.35) -- (.25,0) -- (1,.7) -- (.25,.15) -- cycle;}
\newcommand\crossmark[1][]{%
  \tikz[scale=0.4,#1]{
    \fill(0,0)--(0.1,0) .. controls (0.5,0.4) .. (1,0.7)--(0.9,0.7) ..  controls (0.5,0.5) ..(0,0.1) --cycle;
    \fill(1,0.1)--(0.9,0.1) .. controls (0.5,0.3) .. (0,0.7)--(0.1,0.7) .. controls (0.5,0.4) ..(1,0.2) --cycle;
  }%
}
\usepackage{tikz}
\usepackage{mathrsfs}
\usetikzlibrary{arrows}

\usepackage{cases}
\patchcmd\subequations
 {\theparentequation\alph{equation}}
 {\subequationsformat}
 {}{}

\usetikzlibrary{calc,decorations.pathmorphing,shapes}

\usepackage{fancyhdr}
\newcommand{\bea}{\begin{eqnarray}}
\newcommand{\eea}{\end{eqnarray}}
\newcommand{\be}{\begin{equation}}
\newcommand{\ee}{\end{equation}}

\definecolor{rvwvcq}{rgb}{0.08235294117647059,0.396078431372549,0.7529411764705882}
\definecolor{wrwrwr}{rgb}{0.3803921568627451,0.3803921568627451,0.3803921568627451}

\begin{document}

\title{Minkowski cores in regular black holes:\\ a geometric classification of convergence conditions}

\author{Antonio Panassiti}
\email{antonio.panassiti@phd.unict.it}
\affiliation{INAF, Osservatorio Astrofisico di Catania, Via S. Sofia 78, I-95123 Catania, Italy}
\affiliation{Dipartimento di Fisica e Astronomia “Ettore Majorana”, Universit\`a di Catania, Via S. Sofia 64, 95123, Catania, Italy}

\author{Stefano Liberati}
\email{liberati@sissa.it}
\affiliation{SISSA, Via Bonomea 265, 34136 Trieste, Italy}
\affiliation{INFN, Sez. Trieste, Via Valerio 2, 34127 Trieste, Italy}
\affiliation{IFPU–Institute for Fundamental Physics of the Universe, Via Beirut 2, 34014 Trieste, Italy}

\date{\today}

\begin{abstract}
We investigate how static and spherically symmetric, asymptotically flat regular black holes with Minkowski core and $g_{tt}g_{rr}=-1$ violate the hypothesis of the Hawking--Penrose singularity theorem on convergence conditions. Expressing these conditions in terms of the first and second derivatives of the Misner--Sharp mass function, we prove -- at a purely geometric level and, thus, independently of the underlying dynamics -- that those with a positive leading analytic mass term must violate the null convergence condition (NCC) throughout a neighborhood of the center, unlike geometries with de Sitter core, which are only required to violate the timelike convergence condition (TCC). We construct a novel class of regular geometries with Minkowski core ``from below'', whose mass functions have a negative leading analytic term near the center, proving that, by contrast, they must satisfy the NCC and the TCC near the core but necessarily violate both at some finite distance from the center. We also discuss regular black holes with Minkowski core whose mass functions converge in a non-polynomial manner (``non-analytic'' Minkowski core), proving near-core NCC violation under additional sign and monotonicity assumptions on the geometric quantity $-m''/r$. For an ingoing congruence of radial timelike geodesics with conserved energy per unit mass $E=1$, we show
that, under the stated positivity and asymptotic assumptions, the expansion scalar attains at least one negative minimum
and increases towards zero sufficiently close to a positive analytic Minkowski core.
\end{abstract}

\maketitle

\section{Introduction}
The main theoretical problem of General Relativity (GR) is the presence of spacetime singularities, where the theory ceases to be quantitatively predictive. Singularities are generally located at the beginning of the Universe or at the center of black-hole solutions. In particular, a black hole (BH) forms when a localized distribution of matter undergoes complete gravitational collapse \cite{Oppenheimer:1939ue, 1938ZPhy..108..314D}. Its singularity is usually hidden behind an event horizon, a special hypersurface that marks a critical boundary in the causal structure of spacetime \cite{Hawking:1973uf}. Within classical GR, the singularity
theorems establish causal geodesic incompleteness under their respective geometric and causal hypotheses~\cite{Penrose:1964wq,Hawking:1970zqf}.

The general belief is that the resolution of singularities is closely related to the quantization of the gravitational interaction \cite{Bojowald:2007ky, Bosma:2019aiu, Kuntz:2019lzq, Buoninfante:2024yth}. However, the quantization of physical systems involving gravity, especially in the strong-field regime, has proved to be an extremely arduous challenge, for both technical and conceptual reasons \cite{Kiefer:2025udf, Loll:2022ibq, Bambi:2023jiz}. A more conservative and complementary approach to the singularity problem is represented by modifications of GR that can still be encompassed within a classical field-theoretical description of spacetime. Although different effective models may invoke different physical origins for the corrections and for their technical implementation, they all have led to the construction of the so-called regular black-hole spacetimes \cite{Ansoldi:2008jw, Lan:2023cvz, Bambi:2023try}.

Essentially, regular black holes (RBHs) are defined by a classical geometry and are meant to describe the strong-field regime -- including the phenomenology traditionally associated with event horizons -- but nevertheless do not exhibit any curvature singularities. For this reason, they are generically expected to evade the singularity theorems.

Currently, considerable effort is being devoted to providing these objects with solid theoretical foundations. This includes, for instance, the study of their relation to a variational principle and to the dynamics of gravitational collapse \cite{Ayon-Beato:1998hmi, Ziprick:2010vb, Malafarina:2022oka, Bonanno:2023rzk, Bueno:2024eig, Bueno:2025zaj, Boyanov:2025pes, Carballo-Rubio:2025ntd, Borissova:2026wmn}, as well as the study of their stability properties \cite{Franzin:2022iai, Franzin:2023slm, Stashko:2024wuq, Konoplya:2024lch, Bonanno:2025bgc, Eichhorn:2025pgy, Borissova:2026kwu}. The ultimate goal is to develop a consistent phenomenological description of these objects and, eventually, to probe their astrophysical nature through different observational channels \cite{Carballo-Rubio:2018jzw, Carballo-Rubio:2023ekp, Maselli:2023khq, Buoninfante:2024oxl, Sau:2025aqw}. For a recent status report on this research program, see \cite{Carballo-Rubio:2025fnc}. In this work, we are concerned with understanding how RBHs with Minkowski cores evade the Hawking--Penrose formulation (1970) \cite{Hawking:1970zqf} of the singularity theorem, scrutinizing the violation of the hypothesis regarding the timelike convergence condition (TCC) and the null convergence condition (NCC). Let us clarify the framework in which we operate while summarizing the previous relevant results.

The singularity theorem in the formulation of Penrose (1965) \cite{Penrose:1964wq} presents a limitation when discussing how regular black-hole geometries avoid spacetime singularities. Indeed, in the Penrose formulation one of the key assumptions is the global hyperbolicity of the manifold. For the standard nonextremal static RBHs considered here, the spacetime extension beyond the inner Cauchy horizon is not globally hyperbolic. These geometries therefore fall outside the hypotheses of the Penrose theorem.

More specifically, for RBHs with de Sitter core, such as the Bardeen \cite{1968qtr..conf...87B} and Dymnikova \cite{Dymnikova:1992ux, Dymnikova:2001fb} models, one can verify that the TCC is violated while the NCC is not. The avoidance of the singularity, without running into a contradiction with the Penrose theorem, is only possible because these spacetimes violate global hyperbolicity. On the other hand, for RBHs with Minkowski core, considering specific geometries such as the Ghosh--Culetu \cite{Culetu:2014lca, Ghosh:2014pba} and Simpson--Visser \cite{Simpson:2019mud} models, one can verify that they violate the NCC.

Crucially, the Hawking--Penrose formulation weakens the assumptions on the causal structure of spacetime by requiring the absence of closed timelike curves rather than global hyperbolicity, while strengthening the hypothesis on convergence conditions. Indeed, it strengthens the NCC to the TCC, which already implies the NCC by continuity. The latter formulation thus provides a more suitable point of comparison for investigating whether and how the regularity of black-hole geometries necessarily entails violations of the convergence conditions.

We consider the subset of static and spherically symmetric spacetimes in Schwarzschild coordinates $\{ t, r, \theta, \phi \}$ of the form\footnote{In principle, the most general ansatz with these properties also allows the case $g_{tt}g_{rr} \neq - 1 $.}
\begin{equation}\label{eq_refence_ansatz}
ds^2=-f(r)dt^2+f(r)^{-1}dr^2+r^2d\Omega^2 \, \, ,
\end{equation}
where
\begin{equation}
f(r)=1-\frac{2m(r)}{r} \, \, ,
\end{equation}
with $m(r)$ being the Misner--Sharp mass function \cite{Misner:1964je}. We also require asymptotic flatness, $m(r) \to M>0$ for $r \to \infty$. The regular core replaces the curvature singularity and captures the physics of the region immediately “surrounding” the radial center. At a technical level, the core corresponds to the small-$r$ expansion of $m(r)$.

Historically, the first type of core that has been proposed is the de Sitter one:
\begin{equation} \label{eq:deSitter_core}
\textit{(anti-)de Sitter} \, \, \text{core} \Longleftrightarrow m(r)=m_3r^3+o(r^3) \, ,
\end{equation}
where $m_3\neq0$, with positive (negative) sign for a de Sitter (anti-de Sitter) core. Geometries showing this type of convergence were initially related to modified field equations incorporating vacuum-polarization effects \cite{Poisson:1988wc, Dymnikova:1992ux} or a cosmological constant term, according to the limiting curvature hypothesis \cite{Markov:1982, Markov:1984ii, Frolov:1988vj, Frolov:1989pf, Frolov:2016pav}. The study of how this type of asymptotic inner behavior leads RBHs to violate the hypothesis of the Hawking--Penrose theorem on convergence conditions has been addressed in \cite{Borissova:2025hmj}. There, a modified Bardeen BH with an anti-de Sitter core, characterized by a negative coefficient of the leading term in \eqref{eq:deSitter_core}, is further analyzed.

Instead, RBHs with Minkowski core are characterized by:
\begin{equation}
\textit{Minkowski} \, \, \text{core} \, \, \textit{(from below)} \Longleftrightarrow m(r)=o(r^3) \, ,
\end{equation}
where $o(r^3)$ means that $m(r)/r^3\to0$, with $m(r)>0$ ($m(r)<0$) sufficiently close to the center. These core definitions also require $m'/r^2\to3m_3$ and $m''/r\to6m_3$ for an (anti-)de Sitter core, and both limits to vanish for a Minkowski core. Here regularity means a $C^2$ metric at the center with finite curvature; analyticity of the mass in the radial coordinate alone does not imply a $C^\infty$ metric in Cartesian coordinates. Importantly, $m(r)$ can also vanish non-polynomially (\textit{non-analytic Minkowski} core). Indeed, originally, these spacetimes were proposed by introducing an exponential decoupling of the mass function, $m(r) \propto e^{-\alpha/r}$ \cite{Culetu:2014lca, Ghosh:2014pba, Rodrigues:2015ayd, Xiang:2013sza, Takeuchi:2016oby, Simpson:2019mud}. For instance, RBHs with non-analytic Minkowski core were obtained by using a specific form of nonlinear electrodynamics \cite{Culetu:2014lca}, by resorting to a higher-derivative theory \cite{Rodrigues:2015ayd}, and by incorporating effects of semiclassical gravity \cite{Xiang:2013sza, Takeuchi:2016oby}. Other works addressed more phenomenological aspects, such as their quasinormal-mode spectra and their imaging properties \cite{Tang:2024txx, Boos:2025nzc}.

On a more fundamental level, Li and Lü \cite{Li:2023RegularBlackHoles}, by exploiting a reverse-engineering technique within Einstein gravity coupled to nonlinear electrodynamics, showed that asymptotically flat RBHs with Minkowski core described by the metric ansatz \eqref{eq_refence_ansatz} cannot satisfy the null energy condition everywhere. More recently, in \cite{Panassiti:2025diw}, the dynamical formation of de Sitter and Minkowski cores has been studied within a regularization condition inspired by the asymptotic safety program for quantum gravity \cite{Eichhorn:2026uqj}. In particular, it has been shown that a Minkowski core is formed as a result of gravitational collapse if the scale-dependent Newton coupling vanishes sufficiently fast as a function of the matter energy-density. It was also shown that the formation of a Minkowski core necessarily entails a violation of the null energy condition. To the best of our knowledge, that work provides the first derivation from gravitational collapse of a RBH with a Minkowski core admitting an analytic small-$r$ expansion, $m(r) \propto r^n$, with $n>3$.

The present study thus complements these previous investigations by providing a systematic and purely geometric analysis of the violation of the convergence conditions in RBHs with Minkowski core. In particular, we determine the local pattern of violation, distinguishing between analytic Minkowski cores from above and from below, and identify sufficient conditions for near-core violation in the non-analytic case, thereby contributing to the theoretical understanding of these geometries within the emergent paradigm of non-singular black-hole physics.

The paper is structured as follows. In Sect.\ \ref{sec_convergence_conditions} we review the Raychaudhuri equation, the formulation of the Hawking--Penrose theorem, and the expression of the convergence conditions in terms of the Misner--Sharp mass; in Sects.\ \ref{subsect:Minkowski}-\ref{subsect:nonanalytic_Minkowski} we prove that RBHs with Minkowski cores (including those from below and non-analytic ones) under the hypotheses stated in each subsection violate the NCC either close to the center or at some finite distance from it; in Sect.\ \ref{subsect:expansion} we investigate the behavior of the expansion scalar for radial timelike infall with $E=1$ towards a positive analytic Minkowski core. Sect.\ \ref{sec_conclusion} presents some reflections on our findings and possible future perspectives. We adopt geometric units $c = G_{\text{N}}= 1$.

%------------------------------------------------------------------------

\section{Convergence Conditions}\label{sec_convergence_conditions}
One of the most powerful tools to investigate the nature of a gravitational theory is its geometric interpretation. A pillar of this interpretation is the Raychaudhuri equation \cite{Hawking:1973uf, Kar:2006ms}, which indeed is one of the key ingredients of the singularity theorems. It is an evolution equation for the expansion scalar $\theta$, which characterizes the behavior of a congruence of geodesics on a metric manifold $(\mathcal{M},g)$. Given a vector field $v^{\mu}$ satisfying the normalization condition $v_{\mu}v^{\mu}=2-D$, the Raychaudhuri equation can be written as
\begin{equation} \label{eq:Raychaudhury equation}
\frac{d \theta}{d \tau}=-\frac{1}{D}\theta^2-\sigma_{\mu \nu}\sigma^{\mu \nu}-R_{\mu \nu}v^{\mu}v^{\nu} \, \, ,
\end{equation}
where $\tau$ is the affine parameter associated with the congruence, $D$ denotes the dimension of the subspace transverse to $v^{\mu}$, taking the values $D=3$ for timelike congruences and $D=2$ for null congruences, and $\sigma_{\mu \nu}\sigma^{\mu \nu} \ge 0$ is the quadratic invariant constructed from the shear tensor $\sigma_{\mu \nu}$. Since our discussion will be restricted to spherically symmetric static spacetimes, and to purely radial motion, the twist tensor $\omega_{\mu\nu}$ vanishes identically and therefore is omitted. The expansion scalar measures the fractional rate of change of the spatial volume element orthogonal to the congruence. Positive values of $\theta$ correspond to an expanding congruence, whereas negative values indicate that neighboring geodesics are focusing toward one another.

Violation of a convergence condition can counteract geodesic focusing: a negative Ricci contraction $R_{\mu\nu}v^\mu v^\nu$ contributes positively to the right-hand side of the Raychaudhuri equation. While this contribution does not by itself guarantee an increasing expansion scalar, \textit{e.g.}, since the expansion and shear terms contribute with a negative sign, it is nonetheless true that violation of the convergence conditions is one possible mechanism for avoiding the conclusions of singularity theorems.

Specifically, the Hawking--Penrose theorem establishes timelike or null geodesic incompleteness\footnote{Recent studies have shown that the geodesic completeness of a spacetime does not always bear a one-to-one relationship to the finiteness of the curvature invariants of RBHs \cite{Zhou:2022yio, Lan:2023cvz, Pal:2023rvv, Thaalba:2026abz}. Thus, strictly speaking, certain RBHs are geodesically incomplete.} of a metric manifold $(\mathcal{M}, g)$ under the following hypotheses:
\begin{enumerate}[label=(\roman*)]
\item \textit{Timelike convergence condition (and hence NCC)}:\\
$R_{\mu \nu} v^{\mu} v^{\nu} \geq 0$ for all causal (\textit{i.e.}, timelike or null) vectors $v^{\mu}$.
\item \textit{Generic condition}:\\
every causal geodesic with tangent vector $v^{\mu}$ contains a point where $v_{[\mu}R_{\nu]\rho \sigma[\kappa}v_{\tau]}v^{\rho}v^{\sigma} \neq 0.$\footnote{The generic condition for timelike curves is equivalent to the statement that the tidal tensor, defined by $X_{\mu \nu} = R_{\mu \rho \nu \sigma} v^\rho v^{\sigma}$ , is non-zero somewhere along the timelike curve. More subtly, the generic condition for null curves is equivalent to the statement that the tidal tensor, now defined by $X_{\mu \nu} = R_{\mu \rho \nu \sigma} k^\rho k^{\sigma}$ for any null vector $k^{\mu}$, is somewhere along the null curve not of the “trivial” form $X_{\mu \nu} = k_{\mu}z_{\nu}+z_{\mu}k_{\nu}$, where $z^{\mu}$ is an arbitrary vector 4-orthogonal to $k^{\mu}$.}
\item \textit{Chronology condition}:\\
$\mathcal{M}$ has no closed timelike curves.
\item \textit{Trapped-surface condition}:\\
$\mathcal{M}$ contains a closed trapped surface $\mathcal{T}$.
\end{enumerate}
\begin{figure*}[htbp!]
\centering
    \includegraphics[width=0.47\linewidth]{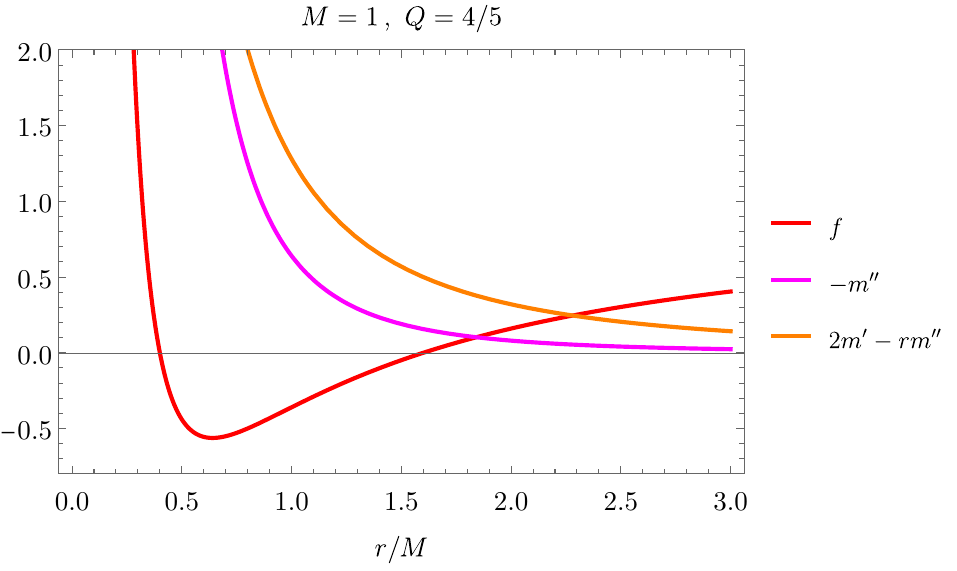} \, \, \, \, 
    \includegraphics[width=0.37\linewidth]{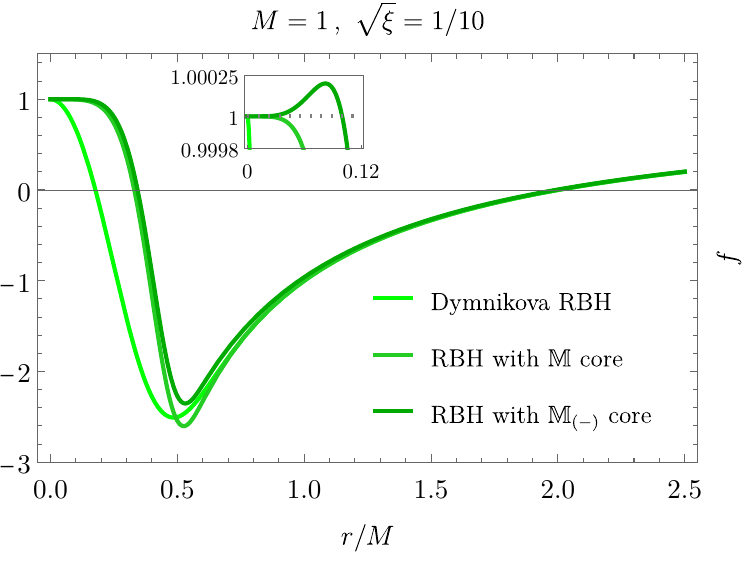}
\caption{Lapse function $f$ and expressions $-m''$ and $2m'-rm''$ for the Reissner--Nordström black hole (left). Lapse functions for the Dymnikova BH with de Sitter core and for regular black holes with Minkowski core and Minkowski core from below. The flatness of the core manifests itself in a faster convergence of the lapse (right). Dimensional quantities in the plots are expressed in units of $M$; in particular, the curves labeled $-m''$ represent $-Mm''$.}\label{fig:RN_Different_Cores}
\end{figure*}

To prove that the concept of a regular black-hole core is precisely intertwined with the violation of the first hypothesis, it is convenient to express the convergence conditions in terms of inequalities involving the mass function. It was proven in \cite{Borissova:2025hmj} that, for the static geometries of the form given in eq.\ \eqref{eq_refence_ansatz}, the condition $ R_{\mu \nu}v^{\mu}v^{\nu} \geq 0$ for \textit{any} causal vector $v^{\mu}$ can be written explicitly as
\begin{equation}\label{eq:TCC}
\begin{aligned}
\text{TCC:} \, \, \, &-m''(r) \geq 0 \\
\\
\text{and} \, \, \, \, \, \, &2m'(r)-rm''(r) \geq 0 \, \, .
\end{aligned}
\end{equation}
The prime denotes a derivative with respect to the radial coordinate. In particular, we have
\begin{align} \notag
&\text{TCC} \Longrightarrow \text{NCC} \\ \notag
&\text{NCC} \centernot \Longrightarrow \text{TCC}
\end{align}
with
\begin{equation}
\text{NCC}: \, \, \, 2m'(r)-rm''(r) \geq 0 \, \, .
\end{equation}
Indeed, the NCC follows by taking a sequence of timelike vectors approaching any given null vector. The full TCC is violated wherever either $-m''<0$ or $2m'-rm''<0$; NCC violation therefore always entails TCC violation (but the reverse implication does not hold). For applications of this framework to non-static scenarios, see \cite{Borissova:2025msp, Borissova:2026ohj}.

For all geometries of the form given in eq.\ \eqref{eq_refence_ansatz}, the curvature term in the Raychaudhuri equation for radial timelike motion is $R_{\mu\nu}u^\mu u^\nu=-m''/r$, whereas radial null vectors obey $R_{\mu\nu}k^\mu k^\nu=0$ identically. Thus, NCC violation is detected by null directions with angular components.

As a familiar example, let us briefly recall which hypotheses are satisfied by the Reissner--Nordström spacetime, defined by the mass function
\begin{equation}
m_{\text{RN}}(r)=M-\frac{Q^2}{2r} \, \, ,
\end{equation}
where $Q$ is the electric charge. The expressions entering the convergence conditions read
\begin{align}
&-m_{\text{RN}}''(r)=\frac{Q^2}{r^3} \, \, , \\
&2m_{\text{RN}}'(r)-rm_{\text{RN}}''(r)=\frac{2Q^2}{r^2} \, \, ,
\end{align}
and the TCC and NCC are trivially satisfied for all $r$, as also shown in the left panel of Fig.\ \ref{fig:RN_Different_Cores}. Thus, at the level of the Raychaudhuri equation we have
\begin{equation}
R_{\mu \nu}v^{\mu}v^{\nu}\ge0 \Longrightarrow \frac{1}{\theta} \geq \frac{1}{\theta_0}+\frac{\tau}{D} \, \, ,
\end{equation}
with $\theta_0 \equiv \theta(\tau=0)$, on an interval where $\theta \neq 0$. If $\theta_0<0$ and the congruence remains defined up to the focusing time, a caustic occurs at some $\tau_{cr}\leq D/|\theta_0|$:
\begin{equation}
\lim_{\tau \to \tau_{cr}^{-}} \theta(\tau)=-\infty \, \, ,
\end{equation}
a result known as the focusing theorem \cite{Hawking:1973uf}. A caustic alone is not a spacetime singularity. For a nonextremal Reissner--Nordström BH, every spherical surface located at $r_{-}<r<r_{+}$ -- with $r_{-}$ and $r_{+}$ roots of $f(r)=0$ denoting, respectively, the Cauchy horizon and event horizon -- is trapped; the usual extension of the spacetime, without additional identifications and hence without introducing periodic timelike coordinates, satisfies chronology. Thus, assumptions (i), (iii) and (iv) of the theorem are satisfied. However, it is worth noting that highly symmetric spacetimes of the form given in eq.\ \eqref{eq_refence_ansatz}, including the Reissner--Nordström BH, violate hypothesis (ii) on the generic condition along radial null geodesics. Thus, strictly speaking, the geodesic incompleteness of the Reissner--Nordström BH cannot be predicted by applying the Hawking--Penrose theorem \cite{Senovilla:1998oua, Bargueno:2021fus}.\footnote{In this sense it is worth revising the assertions made in \cite{Borissova:2025hmj,Borissova:2025msp} concerning the applicability of the Hawking–Penrose theorem to Reissner–Nordstr\"om BHs: radial null geodesics fail the generic condition (ii). The same obstruction occurs in the Bardeen spacetime, so its evasion of the theorem cannot be attributed exclusively to TCC violation, as stated in \cite{Borissova:2025msp}. This qualification concerns the interpretation in terms of singularity theorems and does not invalidate the convergence-condition calculations in those works.}

For the nonextremal RBHs considered here, assuming a chronological extension without additional identifications, hypotheses (iii) and (iv) are satisfied as well, whereas hypothesis (ii) on the generic condition is violated for the same geometric reason as in the Reissner--Nordström spacetime.\footnote{It is worth remarking that less symmetric RBHs with $g_{tt}g_{rr}\neq -1$ may satisfy hypothesis (ii) on the generic condition.} Consequently, the Hawking--Penrose theorem by itself does not force a violation of hypothesis (i) in this metric class. The convergence-condition violations established below instead follow directly from the mass function and its endpoint behavior, under the stated assumptions.

%------------------------------------------------------------------------

\section{NCC Violation in Black-Hole Spacetimes with Minkowski Core}\label{sec_NCC_violation}

We first restrict to mass functions analytic in the one-sided radial coordinate near the center. For RBHs with (anti-)de Sitter or Minkowski cores (including those from below), these can be expanded at $r=0$ as a power series
\begin{equation}
\begin{aligned}\label{eq:mass_function_expansion}
m(r) = \sum_{n=0}^{\infty}m_n r^n = & \, \, m_0+m_1 r+m_2 r^2+m_3r^3 \\
& + m_4r^4 +\mathcal{O}(r^5) \, \, .
\end{aligned}
\end{equation}
At this level, the different types of core can be characterized in terms of conditions on the coefficients $m_n$ of the power series. In particular, for geometries with (anti-)de Sitter core, we have, by definition, $m_0 = m_1 = m_2 = 0$ and $m_3\neq0$, which is associated with a positive (negative) cosmological constant. For geometries with Minkowski core, we have $m_0 =m_1 =m_2 =m_3 =0$. In view of the subsequent discussion of Minkowski cores, it is convenient to denote the coefficient of the leading term of the expansion as $m_s$, which can be either positive or negative.
\begin{figure*}[hbtp!]
    \includegraphics[width=0.47\linewidth]{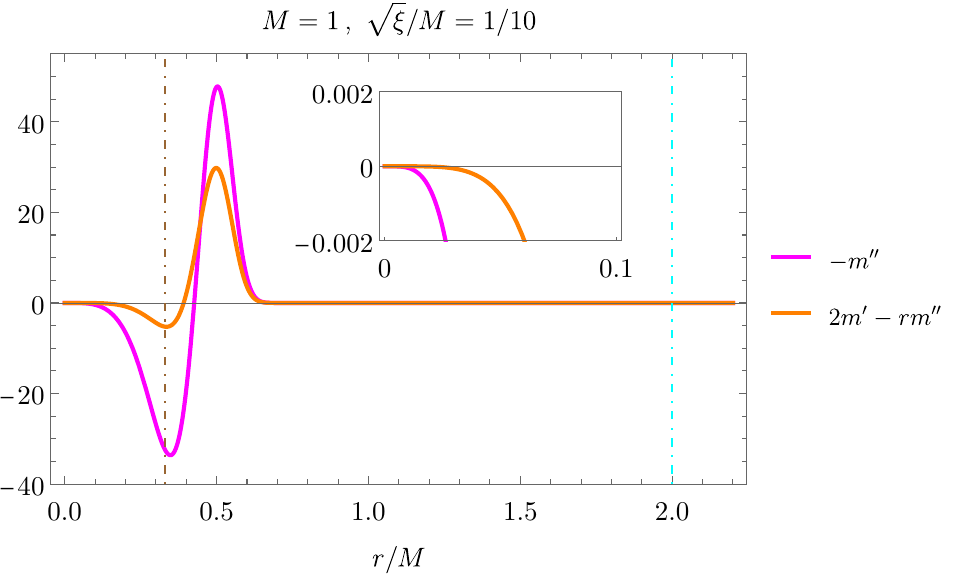} \, \, \, \,
    \includegraphics[width=0.47\linewidth]{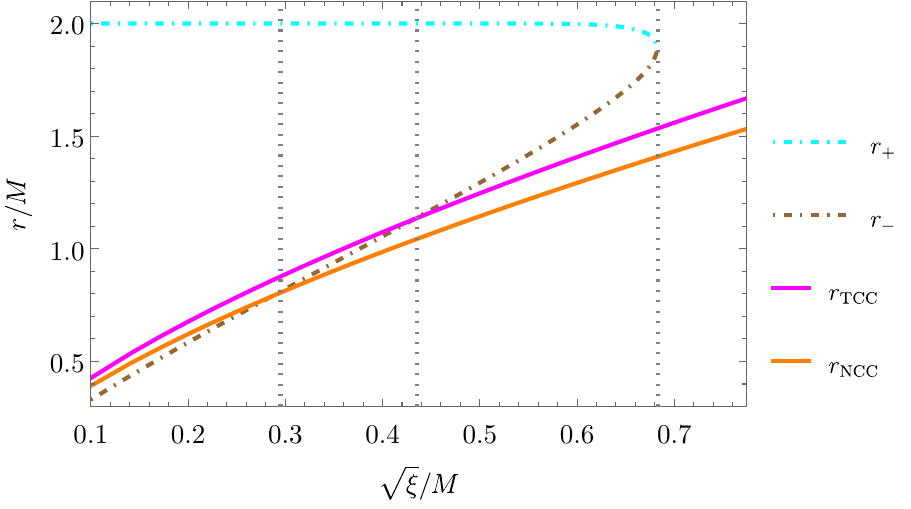}
\caption{Quantities entering the convergence conditions for a fixed value of $\xi$, for the generalized Dymnikova black hole with Minkowski core, defined by the mass function in eq.\ \eqref{eq:geom_Minkowski}. The positions of the event horizon and the Cauchy horizon are displayed as the cyan and brown dash-dotted vertical lines, respectively (left). Curves representing the horizon locations ($r_{+}$ and $r_{-}$) and the maximum radii ($r_{\text{TCC}}$ and $r_{\text{NCC}}$) at which the TCC and NCC are violated, as $\xi$ varies. As $\xi$ increases from small values, four qualitative scenarios are possible: $r_{\text{TCC}}$ and $r_{\text{NCC}}$ both lie in the trapped region; $r_{\text{TCC}}$ lies in the trapped region and $r_{\text{NCC}}$ in the untrapped region; both lie in the untrapped region; a horizonless configuration (right).}\label{fig:GenDym}
\end{figure*}
Then, we can write $m(r)$ and its first and second derivatives as
\begin{align}
&m(r)=m_sr^s + \mathcal{O}(r^{s+1}) \, \, , \\ \label{eq:mprime_expansion}
&m'(r) =  sm_sr^{s-1}+\mathcal{O}(r^{s}) \, \,  , \\
&m''(r) = s(s-1)m_sr^{s-2}+\mathcal{O}(r^{s-1}) \, \, .
\end{align}
From the latter, we can easily get the expressions for the two quantities relevant for the convergence conditions, \textit{including all terms involving the coefficient $m_s$}:
\begin{align}\label{eq:leading_TCC}
-m''(r)=-s(s-1)m_sr^{s-2}+\mathcal{O}(r^{s-1}) \, \, ,
\end{align}
and
\begin{equation}
\label{eq:leading_NCC}
2 m'(r) - r m''(r) = (3s-s^2)m_sr^{s-1}+\mathcal{O}(r^{s}) \, \, .
\end{equation}
Before moving to the analysis of RBHs with Minkowski cores ($s>3$), let us briefly recall the results proved in \cite{Borissova:2025hmj} regarding the validity of the convergence conditions close to the radial center in RBHs with (anti-)de Sitter cores ($s=3$). All results are summarized in Tab.\ \ref{tab:conditions_vs_cores}.

From \eqref{eq:leading_TCC}, for $s=3$ and $m_3>0$, one has $-6m_3<0$. Thus, RBHs with de Sitter cores must violate the first inequality of the TCC close to $r=0$. Since the leading term is strictly negative, there exists a finite radius $r_{\text{TCC}}>0$ such that the TCC is violated throughout $(0, r_{\text{TCC}})$. For $m_3<0$, one has $-6m_3>0$. Thus, RBHs with anti-de Sitter core must satisfy the first inequality of the TCC locally near the center. However, for $s=3$, the term involving $m_3$ in \eqref{eq:leading_NCC} vanishes, and one cannot establish whether the second inequality of the TCC (\textit{i.e.}, the NCC) is satisfied or violated close to the core. Indeed, in our framework there are no assumptions on the value and sign of the coefficients of subdominant terms, $m_z$ with $z >s$.

\subsection{Minkowski core} \label{subsect:Minkowski}
The notion of Minkowski core corresponds to the case $m_s>0$, $s > 3$. From \eqref{eq:leading_TCC}, one has $-s(s-1)m_s<0$. Thus, RBHs with Minkowski core must violate the TCC close to $r=0$, in a finite interval $(0, r_{\text{TCC}})$. The key technical difference between these geometries and RBHs with a de Sitter core is that in \eqref{eq:leading_NCC}, if $s > 3$, the term involving $m_s$ cannot vanish and is always the leading term. The factor multiplying $m_s$ reads $(3s-s^2)$, and for $s > 3 $ it is always strictly negative. By definition of $\mathcal{O}(r^s)$, there exists a finite radius $r_{\text{NCC}}$ such that the NCC is violated throughout $(0, r_{\text{NCC}})$. Thus, we can conclude:
\\[2ex]
I.\ \textit{Asymptotically flat regular black holes with a Minkowski core must violate the first and second inequalities of the TCC, $-m''(r) \geq 0$ and $2m'(r)-r m''(r) \geq0$, in finite regions around the core. Thus, they must violate the NCC in a finite region around the core}.
\\[2ex]
Let us give a specific example. A geometry which generalizes Dymnikova-type BHs and encodes both de Sitter and Minkowski core into a single expression has been obtained in \cite{Panassiti:2025diw} from an asymptotically safe dynamics for gravitational collapse:
\be\label{eq:geom_cores}
m(r)=M \left[ 1-e^{-\frac{r^{3p-3}}{(p-1)(6 \xi M)^{p-1}}} \right] \, , \, \, \, p \geq 2 \, \, ,
\ee
where $\xi>0$ is the dimensionful parameter encoding the scale of the deviation from GR, and $p$ is a dimensionless parameter determining the core type. In particular, due to a non-minimal gravity-matter interaction, one can distinguish within the dynamics an effective energy-momentum tensor and the purely matter sector. During the collapse, the increase in the matter energy-density determines a cutoff in the effective energy-density. Physically, the latter is related to the behavior of the scale-dependent Newton and cosmological couplings at high energies. 

For $p=2$, the effective energy-density asymptotically approaches a finite positive constant as the matter energy-density becomes large, yielding the traditional Dymnikova BH with a de Sitter core. For $p>2$, instead, the effective energy-density vanishes in this limit, scaling as $\epsilon_{\mathrm{eff}}\propto\epsilon^{2-p}$, where $\epsilon$ denotes the matter energy-density. This stronger suppression produces a regular geometry with a Minkowski core. Thus, in relation to this specific dynamics, we have $s=3(p-1)$. Only integer values of $s$ give an analytic radial mass function; the same sign argument applies to noninteger $s>3$ when the displayed leading asymptotics and their differentiated forms hold.

For instance, for $p=3$, we have
\begin{equation}\label{eq:geom_Minkowski}
m_{\mathbb{M}}(r)=M \left[ 1-e^{-\frac{r^{6}}{2(6 \xi M)^{2}}} \right] \, \, ,
\end{equation}
and the expansion of the mass function reads
\begin{equation}
m_{\mathbb{M}}(r)=\frac{r^6}{72 M \xi ^2}-\frac{r^{12}}{(2M)^3 (6\xi)^4}+\mathcal{O}\left(r^{18}\right) \, \, .
\end{equation}
The quantities entering the convergence conditions can be expressed exactly as 
\begin{align}
&-m_{\mathbb{M}}''(r)= \\ \notag
&\frac{r^4 e^{-\frac{r^6}{72 M^2 \xi ^2}} \left(r^3+2\sqrt{15} M \xi\right)\left(r^3-2\sqrt{15} M \xi\right)}{9 M^3 (2\xi) ^4} \, \, , \\ \notag
\\
&2m_{\mathbb{M}}'(r)-rm_{\mathbb{M}}''(r)= \\ \notag
&\frac{r^5 e^{-\frac{r^6}{72 M^2 \xi ^2}} \left(r^3+6 M \xi\right)\left(r^3-6 M \xi\right)}{9 M^3 (2\xi) ^4} \, \, ,
\end{align}
which shows that the TCC and the NCC are violated, respectively, for $r^3<2\sqrt{15}M\xi$ and $r^3<6M\xi$, as shown by the plot in the left panel of Fig.\ \ref{fig:GenDym}. One always has $r_{\text{TCC}}>r_{\text{NCC}}$. The plot in the right panel of Fig.\ \ref{fig:GenDym} shows that four qualitative cases, separated by the black-dotted vertical lines, are possible, based on the interplay between the violations of the convergence conditions and the causal structure. Indeed, regular geometries can represent extremal BHs or horizonless mimickers, depending on whether $\xi$ takes values equal to or greater than a critical value. Starting from low values of $\xi$, an observer coming from radial infinity can experience the violation of both the TCC and NCC in the trapped region between the event and the Cauchy horizon; the violation of the TCC in the trapped region and of the NCC in the untrapped region beyond the Cauchy horizon; both violations in the untrapped region; or both violations fully exposed in a configuration without horizons.
\begin{figure*}[hbtp!]
    \includegraphics[width=0.47\linewidth]{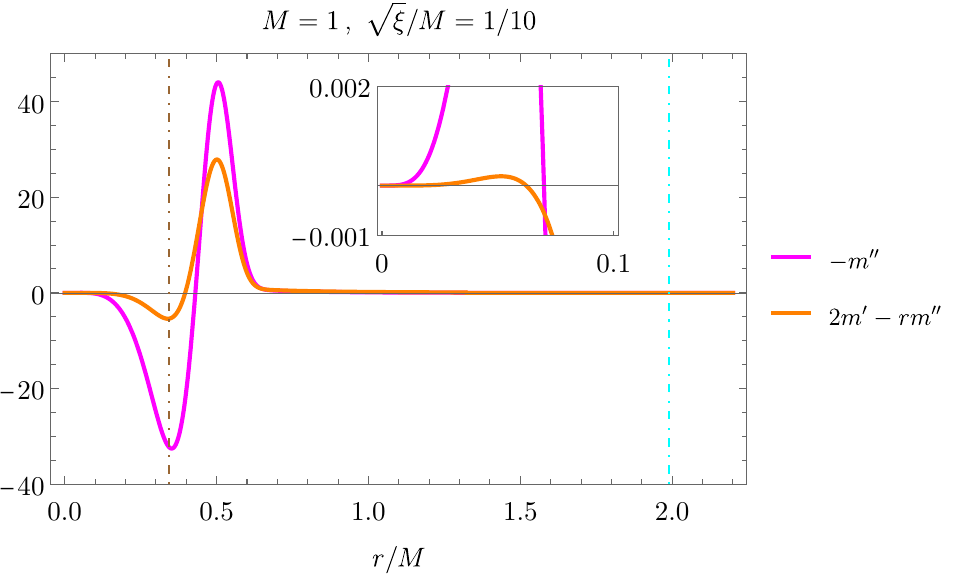} \, \, \, \, \, \,
    \includegraphics[width=0.47\linewidth]{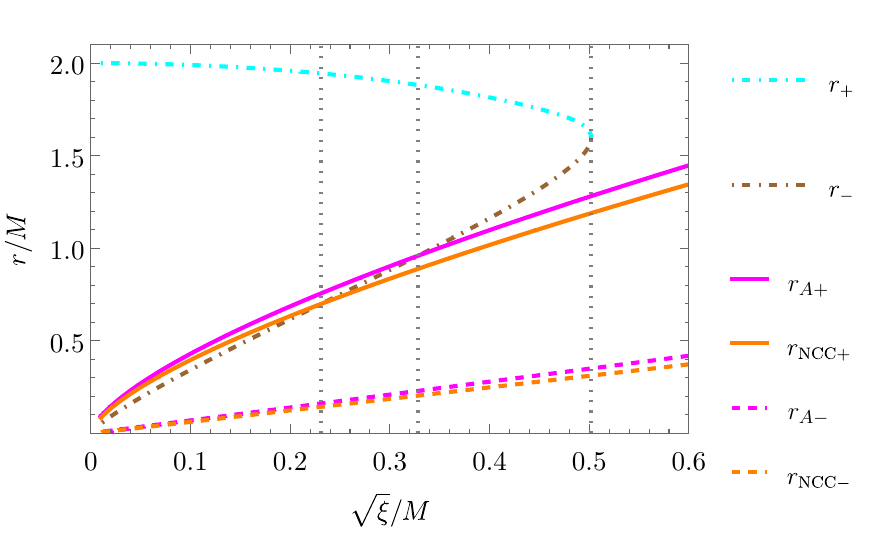}
\caption{Quantities entering the convergence conditions for a fixed value of $\xi$, for the regular black hole with Minkowski core from below, defined by the mass function in eq.\ \eqref{eq:geom_MinkowskiBelow}. The positions of the event horizon and the Cauchy horizon are displayed as the cyan and brown dash-dotted vertical lines, respectively. The inset shows that both convergence conditions are respected close to the core (left). Curves representing the horizon locations ($r_+$ and $r_-$) and the zero radii of $-m''$ and $2m'-rm''$ as $\xi$ varies. The magenta curves $r_{A\pm}$ denote the zeros of $A(r)=-m''(r)$, corresponding to the first TCC inequality. The orange curves give $r_{\text{NCC}\pm}$. For the displayed ordering, the full TCC-violating interval is $(r_{\text{NCC}-},r_{A+})$, so its inner boundary coincides with the NCC boundary. As $\xi$ increases from small values, four qualitative scenarios are possible (right).}\label{fig:BelowMinkowski_TCC_NCC_Horizons}
\end{figure*}

\subsection{Minkowski core from below} \label{subsect:Minkowski_from_below}

The notion of Minkowski core from below corresponds to the case $m_s<0$, $s > 3$. From \eqref{eq:leading_NCC}, one always has $(3s-s^2)m_s>0$. Thus, \textit{asymptotically flat RBHs with Minkowski core from below must satisfy the NCC in a finite interval close to $r=0$}. Moreover, from \eqref{eq:leading_TCC}, one has $-s(s-1)m_s>0$. Thus, \textit{asymptotically flat RBHs with Minkowski core from below must satisfy the TCC in a finite interval close to $r=0$}.

Next, we prove that there exist finite radii $r_{\text{TCC}+}>r_{\text{TCC}-}$ and $r_{\text{NCC}+}>r_{\text{NCC}-}$ such that the TCC and the NCC are violated in the intervals $(r_{\text{TCC}-},r_{\text{TCC}+})$ and $(r_{\text{NCC}-},r_{\text{NCC}+})$, respectively.

Let us start by showing the existence of radii $r_1$ and $r_2$ where $m'(r)$ has opposite signs. From the near-core expansion of $m'(r)$ in \eqref{eq:mprime_expansion}, there exists a sufficiently small radius $r_1>0$ such that $m'(r_1)<0$. On the other hand, asymptotic flatness guarantees that there exists a finite radius $C>r_1$ such that $m(C)>m(r_1)$. Applying the mean value theorem to $m(r)$ on $[r_1, C]$, we obtain a radius $r_2 \in (r_1,C)$ such that $m'(r_2)=[m(C)-m(r_1)]/(C-r_1)>0$. Consequently, $m'(r_1)<0<m'(r_2)$. Applying the mean value theorem to $m'(r)$ on $[r_1, r_2]$, there exists $r_{\text{T}} \in (r_1, r_2)$ such that $m''(r_{\text{T}})>0$. Since $-m''(r_{\text{T}})<0$, continuity guarantees the existence of a finite interval $(r_{\text{TCC}-},r_{\text{TCC}+})$, with $0<r_{\text{TCC}-}<r_{\text{T}}<r_{\text{TCC}+}$, in which $-m''(r)<0$.

Let us now introduce the auxiliary function $Q(r)=-m'(r)/r^2$. From the first part of the proof, we have $m'(r_1)<0<m'(r_2)$, and, thus, $Q(r_2)<0<Q(r_1)$. The mean value theorem applied to $Q(r)$ on $[r_1, r_2]$ therefore guarantees the existence of $r_{\text{N}}\in(r_1, r_2)$ such that $2m'(r_{\text{N}})-r_{\text{N}}m''(r_{\text{N}})=r_{\text{N}}^3Q'(r_{\text{N}})<0$. Since $Q'(r_{\text{N}})<0$, continuity guarantees the existence of a finite interval $(r_{\text{NCC}-},r_{\text{NCC}+})$, with $0<r_{\text{NCC}-}<r_{\text{N}}<r_{\text{NCC}+}$, in which $2m'(r)-rm''(r)=r^3Q'(r)<0$. Thus, we can conclude:
\\[2ex]
II. \textit{Asymptotically flat regular black holes with a Minkowski core from below must violate the first and second inequalities of the TCC, $-m''(r) \geq 0$ and $2m'(r)-r m''(r) \geq0$, in finite regions away from the core. Thus, they must violate the NCC in a finite region away from the core}.
\\[2ex]
Since the proof of the necessary violations does not actually use the stronger convergence property, $m(r)=o(r^3)$, it extends to RBHs with anti-de Sitter core as well. Thus, we can also conclude:
\\[2ex] III. \textit{Asymptotically flat regular black holes with anti-de Sitter core must also violate the second inequality of the TCC, $2m'(r)-rm''(r) \geq 0$, in a finite interval at positive radii. Thus, they must violate the NCC in such an interval.}\footnote{It is worth noting that the modified Bardeen BH with anti-de Sitter core constructed in \cite{Borissova:2025hmj} violates the NCC in a finite region extending arbitrarily close to the core. This does not contradict our result, which establishes the necessary existence of a finite interval of NCC violation without imposing any constraint on the behavior of the NCC arbitrarily close to $r=0$.} 
\\[2ex]
These arguments establish the existence, not uniqueness, of violation intervals. The local sign results do not require a horizon or asymptotic flatness; the finite-radius argument uses positive asymptotic mass, but not a horizon.
\begin{figure*}[hbtp!]
    \includegraphics[width=0.47\linewidth]{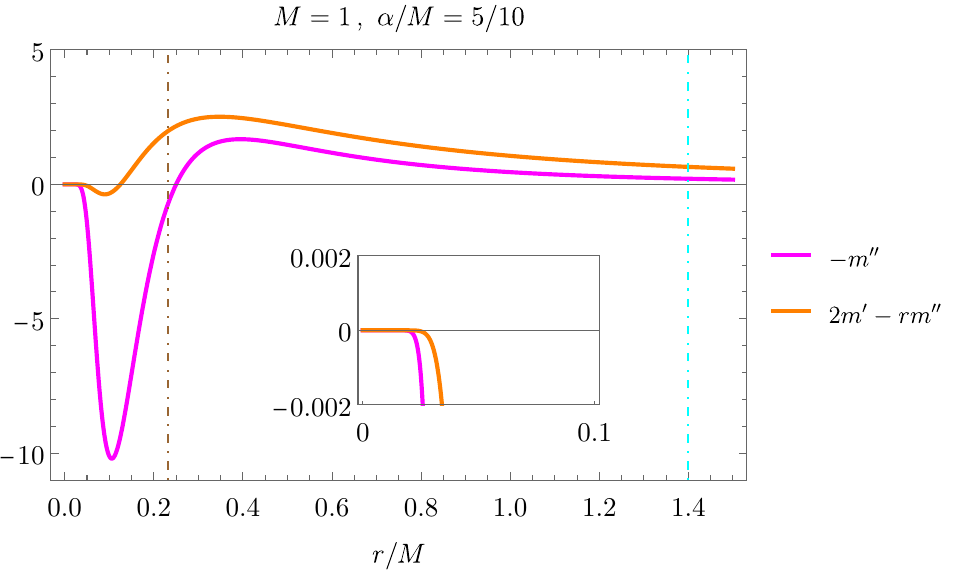} \, \, \, \, \, \,
    \includegraphics[width=0.47\linewidth]{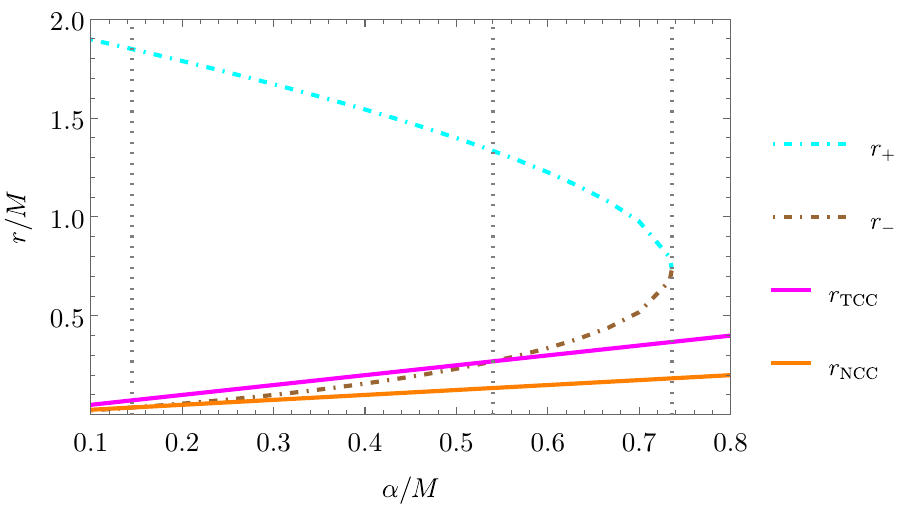}
\caption{Quantities entering the convergence conditions for a fixed value of $\alpha$, for the Simpson--Visser regular black hole with non-analytic Minkowski core, defined by the mass function in eq.\ \eqref{eq:misner_SV}. The positions of the event horizon and the Cauchy horizon are displayed as the cyan and brown dash-dotted vertical lines, respectively (left). Curves representing the horizon locations ($r_{+}$ and $r_{-}$) and the maximum radii ($r_{\text{TCC}}$ and $r_{\text{NCC}}$) at which the TCC and NCC are violated, as $\alpha$ varies. As in the case of the Minkowski core, as $\alpha$ increases from small values, four qualitative scenarios are possible (right).}\label{SV_TCC_NCC_Horizons}
\end{figure*}

Let us now construct a new geometry for this class of RBHs. In analogy with the rationale of \cite{Borissova:2025hmj} for the construction of a geometry with anti-de Sitter core, the simplest procedure to build a RBH with Minkowski core from below consists in multiplying the mass function of a RBH with standard Minkowski core by a suitable factor. Taking into account the example \eqref{eq:geom_Minkowski}, its modified version reads
\begin{equation}\label{eq:geom_MinkowskiBelow}
m_{\mathbb{M}_{(-)}}(r)= M \left[ 1 - e^{-\frac{r^{6}}{2(6 \xi M)^{2}}} \right] \left( \frac{r^2 - \xi}{r^2+\xi} \right) \, \, .
\end{equation}
The corresponding lapse function is displayed in the right panel of Fig.\ \ref{fig:RN_Different_Cores}. The factor in the round brackets provides the change of sign of the coefficient of the leading term in the small-$r$ regime. Indeed, it leads to the following expansion
\be
m_{\mathbb{M}_{(-)}}(r)=-\frac{r^6}{72 M\xi ^2} +\frac{r^8}{36 M \xi ^3} + \mathcal{O}(r^{10}) \, \, .
\ee
In this case, the exact expressions of the quantities entering the TCC and the NCC are quite convoluted. Their behavior is plotted in the left panel of Fig.\ \ref{fig:BelowMinkowski_TCC_NCC_Horizons}, showing that they are violated away from the core. Denote the two zeros of $A(r):=-m''(r)$ by $r_{A\pm}$. In the astrophysical regime $\sqrt{\xi}/M\ll1$, one obtains $r_{A-}\simeq0.70\sqrt{\xi}$, $r_{A+}\simeq1.98(\xi M)^{1/3}$ and $r_{\text{NCC}-}\simeq0.62\sqrt{\xi}$, $r_{\text{NCC}+}\simeq1.82(\xi M)^{1/3}$. Thus the full TCC fails throughout $(r_{\text{NCC}-},r_{A+})$, with its inner boundary below $r_{A-}$. On the other hand, close to $r=0$, we can write
\begin{align}
\label{eq:example_belowMinkowski_TCC}
-m''_{\mathbb{M}_{(-)}}(r)= \frac{5 r^4}{12 M \xi ^2}-\frac{14 r^6}{9 M \xi ^3} + \mathcal{O}(r^8) \, \, ,
\end{align}
\begin{align}\label{eq:example_belowMinkowski_NCC}
2m'_{\mathbb{M}_{(-)}}(r)-r &m''_{\mathbb{M}_{(-)}}(r)= \\ \notag
&\frac{r^5}{4 M \xi ^2}-\frac{10 r^7}{9 M \xi ^3} + \mathcal{O}(r^9) \, \, ,
\end{align}
which confirms that both conditions are satisfied close to the core, in agreement with the behavior displayed in the inset. In the nonextremal black-hole configurations displayed in the right panel of Fig.\ \ref{fig:BelowMinkowski_TCC_NCC_Horizons}, the common inner boundary $r_{\text{NCC}-}$ of full TCC and NCC violation lies in the untrapped region inside the Cauchy horizon. The outer boundaries, $r_{A+}$ and $r_{\text{NCC}+}$ respectively, reproduce the four combinations already seen for the Minkowski core.

\begin{table*}[htbp!]
\caption{\label{tab:conditions_vs_cores}
Convergence conditions necessarily violated (cross-mark) and satisfied (check-mark) by each type of regular black hole. The non-singular geometries are categorized based on their core, \textit{i.e.}, on the behavior of their mass function in the small-$r$ regime. The symbols $\mathbb{M}$ and $\mathbb{M}_{(-)}$ denote spacetimes whose mass functions can be expanded as power series around $r=0$, with a Minkowski core and Minkowski core from below, respectively. The table includes only statements on the features that the geometries have been proved to exhibit in \textit{any} regular gravitational theory.}
\begin{ruledtabular}
\begin{tabular}{l||c|c|c|c} \hline
& \textit{\textbf{dS core}} & $\mathbb{M}$ \textit{\textbf{core}} & \textit{\textbf{anti-dS core}} & $\mathbb{M}_{(-)}$ \textit{\textbf{core}} \\ \hline \hline \hline
TCC close to $ r=0 $ & \crossmark & \crossmark & --- & \checkmark \\ \hline
NCC close to $ r=0 $ & --- & \crossmark & --- & \checkmark \\ \hline \hline
TCC away from $ r=0 $ & --- & --- & \crossmark & \crossmark \\ \hline
NCC away from $ r=0 $ & --- & --- & \crossmark & \crossmark \\
\end{tabular}
\end{ruledtabular}
\end{table*}

\subsection{Non-analytic Minkowski core} \label{subsect:nonanalytic_Minkowski}
We have anticipated that the Misner--Sharp mass of RBHs with Minkowski core proposed in the earlier literature does converge, for $r \to 0^{+}$, as an exponential. This is a paradigmatic example of a function $m(r)$ that cannot be represented by a power series of the type \eqref{eq:mass_function_expansion} around $r=0$. For instance, let us consider the Simpson--Visser BH
\begin{equation}\label{eq:misner_SV}
m_{\text{SV}}(r)=M e^{-\alpha/r}\, \, .
\end{equation}
All derivatives of this mass function vanish at $r=0$, so it cannot be represented by a power series with non-zero coefficients around the center. We label this class as the ``non-analytic'' Minkowski core.

However, at the cost of some generality, we can still conclude that RBHs with non-analytic Minkowski cores must violate both the TCC and the NCC, without specifying a particular solution, provided that some additional hypotheses are satisfied. We assume (a) $m\in C^3$ for $r>0$ and the regular Minkowski-core limits specified above. The following effective-source notation is a geometric definition, not an additional field-equation assumption:
\begin{equation}
G^{\mu}_{\, \, \nu}=T^{\mu \, (\text{eff)}}_{\, \, \, \nu} \, \, , \quad T^{\mu \, (\text{eff)}}_{\, \, \, \nu}=\text{diag}[-E, P_{\parallel}, P_{\perp}, P_{\perp}] \, \, ,
\end{equation}
where $P_{\parallel}$ and $P_{\perp}$ are geometric effective pressures. In Einstein gravity they equal $8\pi$ times the physical pressures in our units. In particular, the angular Einstein tensor gives
\begin{equation} \label{eq_dim_0}
-m''(r)=P_{\perp}(r)r \, \, .
\end{equation}
Second, we assume that (b.1) $P_{\perp}(r)\to0^{-}$ as $r\to0^+$ and (b.2) $P_{\perp}(r)$ has a finite number of local extrema in some neighborhood of the center. Let us show how these assumptions imply the violation of both convergence conditions. Assumption (b.1) already enforces violation of the first TCC inequality; the NCC conclusion additionally uses (b.2).

From (b.1), it follows that there exists $r_{\text{TCC}}>0$ such that $P_{\perp}(r)<0$ for every $r\in (0,r_{\text{TCC}})$. Eq.\ \eqref{eq_dim_0} immediately implies that the TCC is violated close to the core. Moreover, we can reconstruct the first derivative of $m(r)$ as
\begin{equation}
m'(r)=-\int_0^r P_{\perp}(x)\,x\,dx+C \, \, ,
\end{equation}
where $C$ is an integration constant. The regular Minkowski-core limit $m'/r^2\to0$ implies $m'\to0$ as $r\to0^+$, and hence $C=0$. Using
\begin{equation}\label{eq_dim_1}
m'(r)=-\int_0^r P_{\perp}(x)\,x\,dx
\end{equation}
and eq.\ \eqref{eq_dim_0}, we can express the quantity entering the NCC as
\begin{equation}
\begin{aligned}
2&m'(r)-rm''(r)= \\
&-2\int_0^r P_{\perp}(x)\,x\,dx +r^2P_{\perp}(r)
\end{aligned}
\end{equation}
which, upon integrating by parts the first term on the right-hand side, reduces to
\begin{equation}
2m'(r)-rm''(r)=\int_0^r P'_{\perp}(x)x^2\,dx \, \, .
\end{equation}
Due to assumption (b.2), there exists an interval $(0,r_{\text{NCC}})$, with $r_{\text{NCC}} \leq r_{\text{TCC}}$, in which $P_{\perp}(r)$ has no local extrema. Since $P_{\perp}(r)\to0^{-}$ as $r\to0^+$, the pressure must be strictly decreasing in this interval, implying $P'_{\perp}(r) \leq 0 $ for all $r \in (0,r_{\text{NCC}})$. Moreover, since $P_{\perp}(r)$ is strictly decreasing, its derivative cannot vanish identically in any subinterval, so the integrand is non-positive everywhere and strictly negative over a finite interval. Consequently, $2m'(r)-rm''(r) <0$ for $r\in(0,r_{\text{NCC}})$. Therefore, we establish that:
\\[2ex]
IV.\ \textit{Under assumptions }(a)\textit{ and }(b)\textit{, asymptotically flat regular black holes with a non-analytic Minkowski core must violate the first and second inequalities of the TCC, $-m''(r) \geq 0 $ and $2m'(r)-rm''(r) \geq 0 $, in finite regions around the core. Thus, they must violate the NCC in a finite region around the core}.
\\[2ex]

As a representative geometry for this class of RBHs, let us evaluate explicitly the quantities entering the convergence conditions for the Simpson--Visser BH. From the mass function \eqref{eq:misner_SV}, we have
\begin{align}
-m_{\text{SV}}''(r)&=\frac{\alpha M e^{-\alpha/r} (2r-\alpha)}{r^4} \, \, , \\
2m_{\text{SV}}'(r)-rm_{\text{SV}}''(r)&=\frac{\alpha M e^{-\alpha/r} (4r-\alpha)}{r^3} \, \, .
\end{align}
As shown in the left panel of Fig.\ \ref{SV_TCC_NCC_Horizons}, both convergence conditions are violated for $r<\alpha/4$, close to the core. Curiously, the maximum radius at which the NCC is violated is exactly half that at which the TCC is violated. Again, varying $\alpha$, four qualitatively different cases are possible, as shown in the right panel of Fig.\ \ref{SV_TCC_NCC_Horizons}.

%------------------------------------------------------------------------

\subsection{Radial timelike infall}\label{subsect:expansion}

We have established that RBHs with Minkowski cores under the hypotheses above must violate the NCC either close to the center or at some finite distance from it. We now investigate how the core asymptotics affect the contraction of a congruence of radial timelike geodesics. For this purpose, we consider the expansion scalar: $\theta = \nabla_{\mu}v^{\mu}$.

Since $R_{\mu\nu}k^\mu k^\nu=0$ identically for radial null vectors within our metric ansatz, NCC violation is detected by null directions with angular components. The radial timelike expansion is therefore not a direct diagnostic of NCC violation. For positive analytic Minkowski cores, the near-core NCC violation and the timelike behavior derived below instead follow from the same mass-function asymptotics.

To identify the congruence, we choose as affine parameter $\tau$ the proper time. Namely, we have $v^{\mu}=u^{\mu}$ with
\begin{align} \label{eq:tmllkvect}
u^{\mu} =\left[ \frac{1}{1-2m(r)/r}, -\sqrt{2m(r)/r}, 0,0 \right] \, \, ,
\end{align}
which represents the four-velocity of a radially ingoing observer who is initially at rest at radial infinity, \textit{i.e.}, with conserved energy per unit mass $E=1$. This choice is particularly suited to probing the nature of the core, since in this way the asymptotic behavior of the expansion is governed by the mass function rather than by the residual kinetic energy of the infalling observer. For this congruence, the proper time is related to the radial coordinate by $d\tau=-dr/\sqrt{2m(r)/r}$. This vector field consistently satisfies the geodesic equation, $u^{\nu}\nabla_{\nu}u^{\mu}=0$.

To follow this congruence continuously towards a positive core, we assume $m(r)>0$ for all $r>0$ along the path. We further assume $m'(r)=o(r^{-1})$ at infinity. Together with the asymptotic flatness condition $m(r)\to M>0$, these assumptions specify the class of trajectories considered below. It is worth remarking that the mass function of geometries with an anti-de Sitter core and a Minkowski core from below has a zero at a positive value of $r$, after which $m(r)$ becomes negative. A simple zero corresponds to a turning point. This $E=1$ congruence cannot enter the region $m(r)<0$; accessing that region requires a different conserved energy. The following analysis consequently concerns positive cores; a detailed treatment of the other trajectories is left for future investigations.

\begin{figure}[hbtp!]
\includegraphics[width=0.4\textwidth]{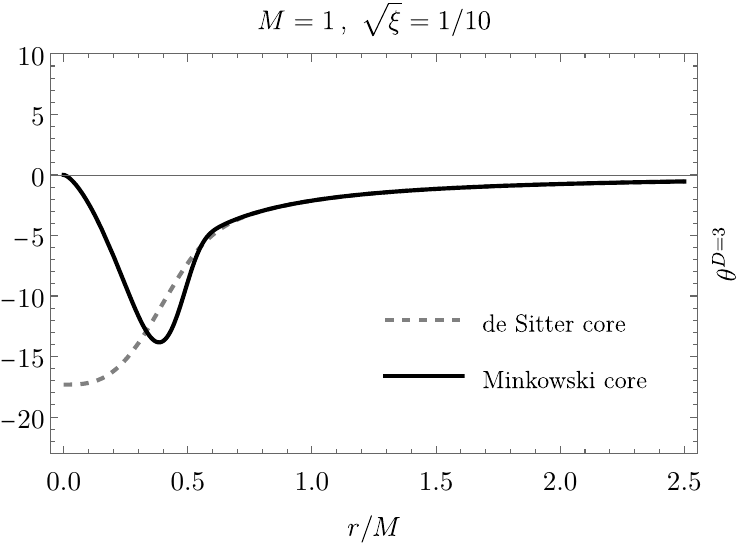}
\caption{Expansion for a congruence of ingoing radial timelike geodesics with conserved energy $E=1$, in the Dymnikova BH with de Sitter core and generalized Dymnikova BH with Minkowski core. For positive analytic cores, the respective limits are a negative constant and zero, approached at infinite proper time. Infall proceeds from right to left. Under the assumptions in the text, the Minkowski-core expansion has at least one negative minimum and increases towards zero sufficiently close to the center, while the congruence continues to contract. A change in monotonicity alone is not exclusive to Minkowski cores.} \label{fig:expansion}
\end{figure}

From the definition of the expansion scalar and \eqref{eq:tmllkvect}, one gets
\begin{equation}
\theta^{D=3}(r) = -\frac{1}{r} \frac{3m(r)+rm'(r)}{\sqrt{2rm(r)}} \, \, .
\end{equation}
The behavior of $\theta^{D=3}(r)$ is plotted in Fig.~\ref{fig:expansion} for the Dymnikova BH with de Sitter core, corresponding to \eqref{eq:geom_cores} with $p=2$, and the generalized Dymnikova BH with Minkowski core defined by \eqref{eq:geom_Minkowski}. Since $dr/d\tau<0$, the curves in this figure must be followed from larger to smaller radii along infall.

For $m(r)=m_s r^s+\mathcal{O}(r^{s+1})$, $m_s>0$, the expansion approaches $-3\sqrt{2m_3}$ for $s=3$, whereas for $s>3$ it tends to zero as $-(s+3)\sqrt{m_s/2}\,r^{(s-3)/2}$. Both the de Sitter and analytic Minkowski central limits are approached only at infinite proper time, since $\Delta\tau=\int_0^{r_0}dr/\sqrt{2m(r)/r}$ diverges for $s\geq3$. Moreover, a transported infinitesimal volume satisfies $d\ln\mathcal{V}/d\tau=\theta$ and hence $\mathcal{V}\propto r^{3/2}\sqrt{m(r)}\to0$. Thus $\theta\to0$ means that the fractional contraction rate tends to zero, not that contraction stops or a nonzero limiting volume remains. For the selected $E=1$ congruence, the vanishing central limit of the expansion therefore distinguishes positive analytic Minkowski cores from de Sitter cores, whose limiting expansion is strictly negative.

The approach to zero also has a definite local monotonicity. For a positive analytic Minkowski core, using $d\theta^{D=3}/d\tau =(dr/d\tau)(d\theta^{D=3}/dr)$, we obtain
\begin{equation}
\frac{d\theta^{D=3}}{d\tau} =\frac{m_s}{2}(s^2-9)r^{s-3} +\mathcal{O}(r^{s-2})>0 \, \, .
\end{equation}
Here the inequality holds for $s>3$ and sufficiently small positive $r$. In this interval, $\theta^{D=3}<0$ while $d\theta^{D=3}/d\tau>0$: the expansion becomes less negative as the observer falls inwards.

Let us now combine this local behavior with the asymptotic one at infinity. Under the assumptions stated above, $\theta^{D=3}\to0$ as $r\to\infty$. Since the expansion is continuous for $r>0$, is negative near the center, and tends to zero at both ends of the trajectory, it must attain at least one negative minimum at a finite radius. Note, however, that additional extrema are not excluded, and so this argument does not establish a unique radius at which the final interval of increasing expansion begins.

Of course, depending on the subleading terms in the mass function, intervals of increasing expansion can also occur for de Sitter cores. Thus, a change in monotonicity alone is not exclusive to Minkowski cores. The distinction established here is that positive analytic Minkowski cores necessarily possess a final near-core interval in which the negative expansion increases towards zero, whereas de Sitter cores have a nonzero negative central limit. These conclusions concern the specified $E=1$ congruence and need not hold for other conserved energies.

\section{Conclusion}\label{sec_conclusion}
The concept of black-hole core allows us to build a taxonomy of regular geometries in a surprisingly economical manner. Here, we have systematized our understanding of how RBHs with Minkowski core (from below) violate the hypothesis of the Hawking--Penrose singularity theorem on convergence conditions. The Hawking--Penrose theorem supplies useful context, but our conclusions follow directly from the mass-function assumptions, since radial null geodesics already violate its generic condition in this metric class. Our findings\footnote{Clearly, our results are consistent with the no-go theorem established by Li and Lü \cite{Li:2023RegularBlackHoles}, which, however, does not determine where such violations must occur.} are summarized in Tab.\ \ref{tab:conditions_vs_cores} and Fig.\ \ref{fig:expansion}. They are compared with the corresponding results for RBHs with (anti-)de Sitter core. Our framework is purely geometric within $g_{tt}g_{rr}=-1$, with the additional hypotheses (a), (b.1) and (b.2) retained for the non-analytic near-core result. As a profound consequence, \textit{our results apply to any gravitational theory and dynamics admitting such regular black-hole spacetimes}.

We already have a concrete example of how the universal and distinctive feature of the Minkowski core manifests itself in specific dynamics. Indeed, within the effective model of gravitational collapse constructed in \cite{Panassiti:2025diw}, it has been demonstrated that, while the dynamics giving rise to RBHs with de Sitter cores violate only the strong energy condition, those giving rise to RBHs with Minkowski cores must also violate the null energy condition. Moreover, the violation of the null energy condition is equivalent to the scale-dependent Newton coupling becoming negative at some stage before eventually vanishing, with both the Newton and cosmological couplings exhibiting a change in monotonicity. This suggests a qualitative analogy with the non-monotonic expansion found here for the $E=1$ congruence approaching a positive analytic Minkowski core. It would be interesting to go further by finding a precise relation between the extrema of these couplings and those of the expansion scalar.

Along similar lines, a natural direction for future research would be to investigate whether the free functions governing the dynamics of regular gravitational theories with second-order equations of motion \cite{Carballo-Rubio:2025ntd, Borissova:2026wmn} exhibit distinctive features in the sector of solutions with a Minkowski core.

Moreover, it would be worthwhile to understand how the classification in Tab.\ \ref{tab:conditions_vs_cores} extends to the most general form of static and spherically symmetric spacetimes, where $g_{tt}g_{rr} \neq -1$. Furthermore, the studies initiated in \cite{Borissova:2025msp, Borissova:2026ohj} for non-static spacetimes could be extended to the different core types. Indeed, moving beyond the static framework allows us to describe black-hole spacetimes in terms of quasi-local rather than teleological horizons, thereby providing a description better suited to the actual astrophysical processes taking place in the strong-gravity regime \cite{Visser:2014zqa, Arrechea:2026hhl}.

Finally, it is worth remarking that, in a fundamental theory, quantum fluctuations occurring in the last stages of gravitational collapse might lead to the formation of either a de Sitter core or a Minkowski core, according to some underlying probability distribution. Thus, at present, one cannot exclude the possibility that RBHs with different core types coexist within the same Universe. In this regard, it would be valuable to investigate whether the radical differences identified at the geometric and dynamical levels translate into differences in phenomenological properties and physical observables accessible to us. This could help clarify whether a Minkowski core is more or less physically viable than a de Sitter core. We hope to explore these issues in future studies.

%------------------------------------------------------------------------

\vspace{3ex}
\section*{Acknowledgements}
A.P.\ acknowledges SISSA for financial support and warm hospitality during a visit in which the idea at the core of this work was initially developed.

%------------------------------------------------------------------------

\nocite{*}

\bibliography{2_paper}

\end{document}